\pdfoutput=1
\documentclass[11pt]{article}
\usepackage[preprint]{acl}
\usepackage{times}
\usepackage{latexsym}
\usepackage[T1]{fontenc}
\usepackage[utf8]{inputenc}
\usepackage{microtype}
\usepackage{graphicx}
\usepackage{booktabs}
\usepackage{float}
\usepackage{tabularx}
\usepackage{amssymb}
\usepackage{xcolor}
\usepackage{tikz}
\usetikzlibrary{arrows.meta,positioning,fit,backgrounds,calc}

\title{Correct Numbers, Wrong Records:\\
  Record-Level Evaluation of LLM Quantity Extraction}

\author{%
  Isabel Casta{\~n}eda$^{1*}$, \enspace
  Naomi Couriel$^{1*}$, \enspace
  Juan Cruz Giner Pulero$^{1}$, \enspace
  Matteo Musacchio$^{1}$, \\
  Mariano G. Beir\'o$^{1,4}$, \enspace
  Yelena Mejova$^{2}$, \enspace
  Kyriaki Kalimeri$^{2,3}$
  \\[4pt]
  \normalsize $^{1}$Universidad de San Andr\'es, Buenos Aires, Argentina \\
  \normalsize $^{2}$ISI Foundation, Turin, Italy \qquad
  $^{3}$UNICEF, New York, NY, USA \qquad
  $^{4}$CONICET, Buenos Aires, Argentina \\
  \normalsize $^{*}$Equal contribution. \quad
  \texttt{\{icastaneda,ncouriel\}@udesa.edu.ar}, \texttt{kyriaki.kalimeri@isi.it}}
\date{}

\begin{document}
\maketitle

\begin{abstract}
  Quantity extraction is usually evaluated field by field, although
  applications need records in which the number, its unit, its
  modifier, and its source mention are jointly correct. We ask
  whether value-level evaluation hides extraction failures that
  matter for developing and choosing systems. On 5{,}262
  expert-annotated quantities from humanitarian reports, we align
  predictions one-to-one with reference mentions and attribute
  record-level errors to individual fields. For a GPT-4.1 extractor,
  F$_1$ falls from 0.91 on values to 0.71 on records. Across six
  model and configuration cells, value and record scores order 3 of
  15 pairs differently. Field-level analysis finds two systematic
  failures that value scores do not see: a small model overpredicts
  the modifier field, and a prompt rule puts the percent sign in the
  unit field, where the reference names the counted entity. In
  controlled reruns, correcting that rule raises the record F$_1$ of
  GPT-4.1 from 0.60 to 0.73, and combined with a modifier constraint
  it raises that of GPT-4o-mini from 0.39 to 0.62, with value F$_1$
  virtually unchanged in both cases. Independent reannotation also
  shows that experts agree on the original event classes for only
  44\% of mentions, so we score what a number refers to on 15
  complete reports under a revised class inventory (633 records,
  $\kappa = 0.85$): the pipeline recovers 90\% of the values but
  only 58\% of the records with class and unit correct.
\end{abstract}

\section{Introduction}

A quantity extracted from text is useful only together with the
entity it counts, how exact it is, the event it describes, and the
source mention that supports it. Evaluations of quantity extraction
mostly score these fields one at a time: whether the numeric value
matches and, separately, whether a unit or a concept matches. A
system then receives credit for a correct number even when the same
output attaches it to the wrong entity or the wrong event. We call
this an \emph{evaluation-unit mismatch}: benchmarks score fields,
while downstream applications use whole records
(Figure~\ref{fig:example}).

\begin{figure}[t]
\centering
\small
\begin{tabular}{p{0.93\columnwidth}}
\toprule
\emph{Source:} ``12{,}000 people received food assistance, while
3{,}000 households were displaced.'' \\
\midrule
\end{tabular}

\smallskip
{\setlength{\tabcolsep}{3.5pt}
\begin{tabular}{@{}lllccc@{}}
\toprule
 & & & & \multicolumn{2}{c}{record credit} \\
\cmidrule(l){5-6}
Value & Unit & Refers to & \shortstack{value\\credit} & HumSet & external \\
\midrule
12{,}000 & \emph{households} & assistance & \checkmark & $\times$ & $\times$ \\
3{,}000 & households & \emph{assistance} & \checkmark & \checkmark & $\times$ \\
\bottomrule
\end{tabular}}
\caption{The evaluation-unit mismatch. Both predicted values are
correct, so value-level evaluation gives full credit. The first
record counts households instead of people, and record-level scoring
rejects it on both benchmarks. The second files a displacement as
assistance. The HumSet record (value, unit, modifier, mention) does
not include what a number refers to, because the original event
labels are unreliable, so it accepts this record; the external
benchmark, whose classes annotators apply consistently, rejects it
(Section~\ref{sec:results-generality}).}
\label{fig:example}
\end{figure}

Humanitarian reporting makes the mismatch costly. The same number may
refer to people affected, people assisted, or damaged buildings, and
reports repeat and sometimes revise their main figures, which only
annotation at the level of individual mentions keeps visible.

A record can be correct only if its value is, so on a fixed
alignment a record score never exceeds the value score. The
ordering of the two scores therefore follows from the definition.
What is
open is how large the gap is, which fields produce it, how much of
it reflects extraction errors rather than reference errors, and
above all whether it changes which system a developer would choose,
since a configuration that recovers more numbers may deliver fewer
usable records. We study these
questions on the quantitative annotation layer of
HumSet~\citep{fekih2022humset, liberatore2024quantitative}. On
5{,}262 annotated records, a GPT-4.1 extractor reaches value-level
F$_1$ 0.91 and anchored-record F$_1$ 0.71; of the 20 points between
them, 12 come from the unit, 6 from the modifier, and 1 from
anchoring. The original annotation also labels every number with one
of three event classes, but independent annotators agree on these
labels too rarely for them to serve as a reference, so we leave them
out of the record, report them as a diagnostic, and measure what a
number refers to on a separate benchmark built with a revised class
inventory.

A low record score shows that an extraction fails. It does not show
whether the model, the extraction schema, or the reference is at
fault; for that we use field-level attribution, controlled
interventions, and independent annotation. The paper asks three
questions.
\begin{description}
  \item[RQ1] How much does value-level evaluation overestimate
    record-level performance, and which fields account for the
    difference?
  \item[RQ2] Which failures does value-level evaluation conceal, can
    they be traced and repaired, and do they change the preferred
    configuration or model?
  \item[RQ3] How far do these conclusions depend on the reference
    annotations, the matching rules, and the corpus?
\end{description}

Joint evaluation of structured extraction is well established
(Section~\ref{sec:related}). We make four contributions. First,
evidence that value-level evaluation is blind to large and
reproducible configuration failures: for two models, a targeted
correction raises record F$_1$ by 0.13 and 0.23 while value F$_1$
moves by less than 0.003. Second, the diagnosis behind those
corrections: field-level attribution and a comparison of record
types trace the losses to an overpredicted modifier field and to a
prompt rule that conflicts with the reference convention for
percentages. Third, the consequences for system selection: among six
model-by-configuration cells, value and record scores order 3 of the
15 pairs differently, and for a small model the configuration that
gains 0.080 at value level loses 0.041 at record level, a reversal
whose statistical support we qualify. Fourth, an account of how far
the measured errors can be attributed to the model, from a blind
reannotation, a missing-field audit, and sensitivity checks on the
matching rules; the same work shows that the original event label is
too unreliable to score.
The dataset comes from
\citet{liberatore2024quantitative}; the review tool used to audit it
is described by \citet{musacchio2026quanreview}; neither paper
evaluates a model at record level.

\section{Related Work}
\label{sec:related}

\paragraph{Humanitarian NLP.}
Most NLP for crisis response has targeted short, user-generated
text~\citep{alam2021crisisbench,alam2021humaid}. HumSet shifted
attention to the longer documents that humanitarian analysts read,
releasing 17K expert-curated reports with entry-level
annotations~\citep{fekih2022humset}, and
\citet{liberatore2024quantitative} added the quantitative layer we
use in this work. \citet{cafferata2026geolocation} address the
complementary problem of resolving the locations that reported
quantities refer to, on the same corpus family. Several systems
extract structured impact data from situation reports and news:
causal evidence pairs from ReliefWeb~\citep{zhang2026causal},
displacement figures for IDMC~\citep{poletto2021displacement}, and
event records from UNDRR documents~\citep{andreozzi2026undrr};
\citet{rocca2023humanitarian} survey the field. As far as the
published evaluations show, these systems are scored field by field,
and none reports a per-record verdict.

\paragraph{Evaluating information extraction.}
Record-level scoring has a long history. MUC-4 aligned response
templates one-to-one with key templates before scoring their
slots~\citep{chinchor1992muc4}, and the i2b2 medication challenge
ranked systems by ``horizontal'' F$_1$ over complete multi-field
entries~\citep{uzuner2010medication}. Template filling returned with
the alignment-based CEAF-REE metric~\citep{du2021gtt}, whose deployed
implementation dropped the one-to-one constraint for several
years~\citep{chen2023unified}. These works establish the principle.
They do not ask how value-level and record-level verdicts differ on
the same output, which field causes the difference, or whether the
difference changes the choice of system. In open information
extraction the choice of matcher alone changes system
rankings~\citep{bhardwaj2019carb}, which is why fact-level evaluation
replaced token overlap there~\citep{gashteovski2022benchie}. In
measurement extraction, the winning MeasEval system scored 0.861 on
quantity spans but 0.519 overall; that overall score averages
independently scored components, and no per-record verdict is ever
formed~\citep{harper2021measeval}. CQE likewise evaluates value,
unit, and concept separately~\citep{almasian2023cqe}. Our framework
keeps per-field scores but makes the record the unit, and it anchors
every comparison at character positions. This sidesteps the
event-individuation problem of template-level
scores~\citep{gantt2023individuation}, although repeated values and
imperfect offset recovery remain sources of ambiguity. Closest to
our task, \citet{parajuli2025numeric} model a numeric assertion as
an entity, an attribute, and a quantity, which supports the premise
that a number alone is not a fact; we contribute the evaluation side
of that view. Closest to our findings, \citet{tan2026diagnosing}
report that macro-F$_1$ roughly halves when evidence extraction is
scored on full tuples, and that aggregation queries then fail. The
drop itself is thus established. What we add is the link from the
evaluation level to system selection, the field-level cause of a
reversal, and an assessment of how much of the measured loss the
reference annotations can support, on a much larger expert
benchmark.

\paragraph{Annotation quality and agreement.}
References carry errors of their own. Label errors are common in
widely used test sets and change model
rankings~\citep{northcutt2021pervasive}; re-annotation of TACRED and
CoNLL-03 changed conclusions about the systems evaluated on
them~\citep{alt2020tacred,rucker2023cleanconll}; with LLMs, apparent
model failures often turn out to be reference
failures~\citep{nahum2025better}. Pre-annotation anchors
annotators~\citep{fort2010preannotation,lingren2014preannotation},
and labels produced with LLM assistance inflate the measured
performance of the assisting model when reused as a
reference~\citep{schroeder2025human}. For that reason our evaluation
reference is kept free of model output, and we report chance-corrected
agreement~\citep{cohen1960coefficient} for every label we score or
decline to score.

\section{Benchmark and evaluation framework}

\subsection{Dataset}
\label{sec:dataset}

HumSet~\citep{fekih2022humset} contains about 17K humanitarian
documents in English, French, and Spanish, curated by analysts
through the DEEP platform~\citep{tamagnone2023deep} between 2018 and
2021. It has no annotation of the numbers in the text.
\citet{liberatore2024quantitative} added one for a sample of the
corpus. From the 90{,}534 unique English entries they kept those
with at least three numbers, a country code, sector information, and
at least 100 tokens, and sampled 780 excerpts stratified by sector
and country. Three domain experts annotated the excerpts in
INCEpTION over two rounds (final-round agreement $F_1 = 0.86$,
$\gamma = 0.80$), tagging spans and the relations between them. The
schema has six labels: \emph{Number}; \emph{Unit}, the entity the
number counts; \emph{Modifier}, a word that qualifies how exact the
number is (\emph{about}, \emph{at least}, \emph{up to}); and
three event labels, \emph{EventP} for direct impact on people,
\emph{EventA} for assistance, and \emph{EventO} for everything else.
The number is tagged first and the other spans are linked to it. We
extract the fields \emph{quantity}, \emph{unit}, \emph{modifier},
and \emph{eventType}, and score the first three as the
record.\footnote{Of the 780 sampled excerpts, the distributed
release has annotation folders for 778, and 775 of these hold a file
from the assigned annotator; 748 of the 775 have at least one
annotation, for 5{,}262 event-level records in all. The count flow from the
original XMI is exact: the batches hold 5{,}329 Number spans, of
which 67 govern no relation (four of these appear only as the
dependent of another span's relation) and so produce no record;
$5{,}329 - 67 = 5{,}262$. Two conversion artefacts are documented:
176 multi-unit and 250 multi-event relations are collapsed to one
dependent each; the effect on the unit is bounded in
Section~\ref{sec:architecture}. The resampling unit of every
bootstrap is the excerpt file.}

\subsection{Three layers of reference, and what each is for}
\label{sec:architecture}

\paragraph{The evaluated reference.} All HumSet scores in this paper
are computed against the converted reference layer, which no model
output influenced, unless the blind set is named; the external
benchmark has its own gold. Because the conversion keeps only one of
several annotated units for 176 numbers, we also scored a prediction
as correct if it matches any annotated unit: semantic-record F$_1$
moves from 0.720 to 0.730 and anchored-record F$_1$ from 0.710 to
0.720, so the collapse does not drive the headline result.

\paragraph{The corrected layer.} The reference was also audited with
QuanReview~\citep{musacchio2026quanreview}, which aligns it with an
LLM extraction stream and routes conflicts to human reviewers.
Because a model took part in producing it, the corrected layer is
never used to score a model here; Appendix~\ref{app:interface}
reports an audit of its automatic routes.

\paragraph{The blind reannotation set.} Seventy excerpts, a random
sample of the 775, were annotated again from the raw text by
annotators who saw neither the reference nor any model output, and
curated by a third person into 450 records, after the pipeline and
the metric definitions were frozen. The excerpts are not new to the
pipeline, so the set tests robustness to an independent reference,
not generalisation to unseen text. It also measures how reliably
experts apply the schema. Two annotators each annotated all 70
excerpts, and a third annotated nine of them. The two align 86\% of
their mentions and agree with F$_1$ 0.85 on the
value, 0.70 on value and unit, and 0.64 on the record of value,
unit, and modifier. On the event class they do not agree: for a
value-matched mention they chose the same class in only 44\% of
cases (151 of 341; 148 of the 279 mentions to which both assigned a
class, 53\%; Cohen's $\kappa$ 0.17 over all 341, with a missing
class counted as a category), and with the class included their
records agree with F$_1$ 0.28. A label that two experts assign
differently more often than not is not a reliable basis for
comparing models under this annotation protocol, so the record we
score on HumSet does not include it.

\subsection{Record-level evaluation}
\label{sec:staircase}

A reference or predicted quantity is a record $r$ = (value, unit,
modifier, mention), where the mention is a character span in the
source text. We evaluate at three principal levels. \emph{Value
correctness}: the normalised numeric value matches (``5 million''
$\equiv$ ``5{,}000{,}000''). \emph{Semantic record correctness}:
value, unit, and modifier are jointly correct. \emph{Anchored record
correctness}: the semantic record is in addition linked to the
correct source mention, checked as overlap between the quantity
spans. On a fixed alignment the true positives of the three levels
are nested, so the scores are ordered by construction; the size of
the steps is the empirical question. Exact identity of the span is
reported as a provenance diagnostic. ``Record'' here means the
fields that the HumSet reference annotates reliably. It does not say
whether the number is tied to the right event: the original event
class is scored separately, as a diagnostic, and what a number
refers to is evaluated on the external benchmark
(Section~\ref{sec:results-generality}). Appendix~\ref{app:staircase}
has the full staircase and Appendix~\ref{app:repro} the matching
rules.

Records are paired by exact maximum-weight one-to-one assignment
(Hungarian algorithm). The score of a candidate pair combines
quantity-span intersection-over-union (IoU) with normalised-value,
surface-form, and unit agreement ($3\,\mathrm{IoU} +
2\,[\mathrm{value}] + 0.5\,[\mathrm{text}] + 0.25\,[\mathrm{unit}]$);
a pair is eligible only if the spans overlap or the values or
surface forms agree, and both sides are sorted by position, so the
assignment is deterministic. Position-primary scoring is what
disambiguates repeated values, which occur in 250 of the 775
excerpts. Because the pairing score uses value and unit agreement,
which are later evaluated, we checked that the matcher does not
create the agreement it measures: a matcher using span IoU alone
yields value-level F$_1$ 0.889 instead of 0.905, anchored-record
F$_1$ 0.708 instead of 0.710, and an identical exact-span score. At
every level we report precision over predicted records, recall over
reference records, and F$_1$, with excerpt-level bootstrap
confidence intervals (1{,}000 resamples). Predictions on the 27
excerpts whose reference is empty stay in the evaluation and count
as false positives; the GPT-4.1 layer makes 6 such predictions.

We report two decompositions and keep them apart. The \emph{gap
decomposition} answers RQ1: among value-matched pairs, the true
positives lost between the value level and the anchored-record level
are divided among unit, modifier, and anchoring by an exact Shapley
decomposition, and each lost pair is worth
$2/(N_{\mathrm{ref}}+N_{\mathrm{pred}})$ in F$_1$. The
\emph{total-loss decomposition} starts from a perfect score and also
counts records the model never finds, value errors, and exact
boundaries (Appendix~\ref{app:staircase}).

\paragraph{Missing reference fields.} Some reference records lack a
unit (506) or an event label (770): the annotator linked no such
span. We score under two assumptions. Treating the absent field as
not assessable is the optimistic one, since a hallucinated field is
never penalised there; counting any predicted field against an
absent reference field is the pessimistic one, since a correct
prediction is then penalised for an annotation omission. Modifiers
are always scored strictly, because a reference without a modifier
is read as an unqualified quantity; Section~\ref{sec:results-models}
examines that reading. To find out which assumption is closer for
the unit, we audited a random sample of 100 records missing each
field (seed 42). Two annotators judged independently, from the
source text, whether it states the missing field, and a third author
adjudicated. The annotators agreed on whether the field is
stated in 97.0\% of records (Gwet's AC1 0.97; $\kappa$ is
uninformative at this prevalence) but on which class in only 44\%
($\kappa = 0.22$). After adjudication, the text states the unit in
96 of 100 unit-missing records, so a missing unit is almost always
an annotation omission. We therefore add a third, \emph{audited}
policy: a missing unit is scored against the adjudicated unit where
the text states it, and any predicted unit counts as an error where
it does not. The projection to the corpus and its interval are
specified in Appendix~\ref{app:repro}.

\section{Results}

\subsection{The record-validity gap (RQ1)}
\label{sec:results-gap}

Table~\ref{tab:gap} shows the three principal levels for the GPT-4.1
extraction layer on the full evaluation set (775 excerpts, 5{,}262
reference records, 5{,}058 predictions). Value-level F$_1$ is 0.905
(95\% CI $[0.895, 0.916]$; precision 0.924, recall 0.888).
Semantic-record F$_1$ is 0.720 ($[0.699, 0.742]$), anchored-record
F$_1$ 0.710 ($[0.689, 0.732]$), and exact provenance 0.658
($[0.636, 0.682]$). Under the strict policy the three record-level
figures are 0.642, 0.633, and 0.590. Under the audited policy,
projected from the 100 audited unit-missing records, semantic-record
F$_1$ is 0.697 ($[0.674, 0.720]$, resampling excerpts and audit rows
together) and anchored-record F$_1$ 0.686 ($[0.664, 0.709]$), much
closer to the optimistic assumption than to the strict one: among
audited records with a correct value, the predicted unit is
compatible with the adjudicated one in 71.6\% of cases (63 of 88).
After adjustment for missing unit annotations, record F$_1$ is thus
just under 0.70, against 0.905 for values alone. These estimates
cover value, unit, and modifier, and the anchored one also the
mention; they do not establish that a record describes the right
event.

The gap is uneven across excerpts. Among the 748 excerpts with at
least one reference record, the median gap between value and
anchored-record F$_1$ is 10 points; in at least a quarter the two
scores coincide, and in 37\% the gap exceeds 20 points. The value
score of an excerpt carries some information about its record score
(Spearman's $\rho = 0.54$; Figure~\ref{fig:excerpts} in
Appendix~\ref{app:staircase}), but not enough to rely on. Of the
excerpts with value F$_1$ of at least 0.90, 31\% have record F$_1$
below 0.70 (143 of 463), and of those with a perfect value score,
55\% contain at least one wrong record (191 of 349).

\begin{table}[h]
\centering
\small
\caption{The record-validity gap for the GPT-4.1 layer on HumSet
($n{=}5{,}262$ reference, $5{,}058$ predicted records). Primary
policy: absent reference unit not assessable; F$_1$ under the strict
policy in the last column. The last two rows are diagnostics; the
last adds the v1 event class, which is not part of the record
(Section~\ref{sec:architecture}).}
\label{tab:gap}
{\setlength{\tabcolsep}{4pt}
\begin{tabular}{@{}lcccc@{}}
\toprule
Level & P & R & F$_1$ & strict \\
\midrule
Value                  & 0.92 & 0.89 & 0.91 & 0.91 \\
Semantic record        & 0.74 & 0.71 & 0.72 & 0.64 \\
Anchored record        & 0.72 & 0.70 & 0.71 & 0.63 \\
\addlinespace
\emph{Exact provenance (diag.)} & 0.67 & 0.65 & 0.66 & 0.59 \\
\emph{Anchored + v1 event (diag.)} & 0.43 & 0.41 & 0.42 & 0.29 \\
\bottomrule
\end{tabular}}
\end{table}

\subsection{Which fields account for the gap (RQ1)}
\label{sec:results-binding}

Conditioning on a correct value locates the loss. Of the 4{,}672
value-matched records, 3{,}662 are complete anchored records; the
1{,}010 that are not make up the 19.6 F$_1$ points between the two
levels. The gap decomposition assigns 12.3 points to the unit, 6.0
to the modifier, and 1.2 to anchoring. The errors rarely coincide:
608 of the lost records fail on the unit alone, 288 on the modifier
alone, 55 on anchoring alone, and 59 on more than one criterion. The
unit is correct in 85.8\% of value-matched records and the modifier
in 92.8\%, and their joint rate of 0.796 is close to the product of
the two, 0.797 ($\Delta = -0.001$, 95\% CI $[-0.004, +0.002]$),
which suggests little aggregate association between unit and
modifier errors in this output. The same holds in five of the six
cells of the crossed experiment below. The exception is GPT-4o-mini
under the task configuration, where the two errors occur together
more often than chance ($\Delta = +0.030$, $[+0.017, +0.042]$).
Among value-matched records whose reference has a unit, the
predicted unit is wrong in 15.7\%: in 60\% of these errors the model
names a different entity or measure, in 38\% it gives no unit, and
only 2\% differ by inflection alone.

\paragraph{The event class, measured separately.} Adding the v1
event class to the record would lower anchored-record F$_1$ from
0.710 to 0.416. We do not count that loss as model error, because
experts disagree on the label, although some differences persist
where the annotators agree. On the blind
set, 337 of the 341 value-matched mentions also have a model
prediction. Where the two experts agree on the class (148), the
model contradicts their shared label in 31.1\% of cases; where they
disagree (189), it lands on one of the two human readings 87.8\% of
the time. The v1 label therefore mixes model error with an
unreliable label, which is why what a number refers to is measured
on the external benchmark (direction of the errors in
Appendix~\ref{app:staircase}).

\subsection{Failures that value scores conceal, and their repair (RQ2)}
\label{sec:results-models}

A crossed experiment, three models by two extraction configurations
with all six cells run over the 775 excerpts, separates model
effects from configuration effects (Table~\ref{tab:corpus-models} in
Appendix~\ref{app:repro}). The \emph{task} configuration sends the
benchmark's own task-specific prompt to the model in one call per
excerpt; the model fills every field, and character offsets are
aligned afterwards. The \emph{generic} configuration is a
general-purpose humanitarian extraction pipeline (LangExtract with
its own prompt and few-shot example) whose output a fixed adapter
maps onto the benchmark fields; there the modifier can only be one
of 13 hedge phrases directly preceding the number. The two differ in
more than the prompt, so their contrast is one between pipelines.
Comparing the cells field by field exposes two systematic failures
of the task configuration that value scores do not register. We
describe each with the intervention that tests it, and then what
they do to the ordering of systems.

\paragraph{Modifier overprediction.} The task configuration is the
better extractor of numbers: it recovers 771 reference values the
generic pipeline misses, against 233 the other way. Much of its
record loss comes from the modifier field, which it lets the model
fill freely. On quantities the reference leaves unqualified,
GPT-4o-mini adds a modifier in 26.9\% of cases (945 records); GPT-5
and GPT-4.1, given the same prompt, do so in 1.7\% and 2.7\%. Among
the 3{,}144 reference records whose value both GPT-4o-mini cells
recover, the task configuration breaks 516 complete records and
repairs 201, and 363 of the breaks involve the modifier.

Because the output of every cell is saved, this can be tested
without a new model call. Keeping the
model's modifiers only when they belong to a list of 13 hedge
phrases raises the anchored-record F$_1$ of the task configuration
from 0.379 to 0.452 ($+0.073$, $[+0.058, +0.088]$); value F$_1$ is
unchanged by construction. Reading the modifier from the source text
by one rule for both configurations raises it to 0.469. The list
works mostly by removing false additions, and only the text rule
also recovers more true modifiers (Appendix~\ref{app:repro}); we use
the list below because it is the simpler intervention. For the two
larger models neither changes the ordering.

Whether the additions are errors depends on the reference, which
was not audited for missing modifiers; Appendix~\ref{app:repro}
examines alternative treatments. Most additions are words such as
\emph{m-o-m}, \emph{from}, and \emph{total}, which do not say how
exact the number is.

\paragraph{The percent sign: a schema mismatch.} The loss is not
spread evenly. Percentages are 31\% of the reference records
(1{,}639), and on them the task configuration of GPT-4o-mini trails
the generic pipeline by 0.099 at record level ($[-0.134, -0.065]$),
against 0.010 ($[-0.048, +0.028]$) on the other records; the
difference between the two effects is itself supported ($-0.088$,
$[-0.138, -0.037]$). The modifier constraint helps both groups and
still leaves a deficit on percentages ($-0.062$,
$[-0.091, -0.034]$). GPT-5 shows the same pattern: on percentage
records it gains 0.037 at value level and loses 0.080 at record
level ($[-0.122, -0.040]$).

The mismatch arises from how percentages are represented. The
reference writes ``87 per cent'' as the quantity and names the
counted entity (``respondents'') as the unit; none of its percentage
records has a bare percent as unit. The task prompt of the crossed
experiment, which we had revised to keep units out of the quantity
span, lists ``per cent'' among its example units, and all three
models follow it. Putting the percent sign in the unit field is a
reasonable representation; under the benchmark schema it loses the
counted entity. The conflict went unnoticed until the field
comparison because value F$_1$ remained virtually unchanged.

\begin{figure}[t]
\centering
\includegraphics[width=0.95\columnwidth]{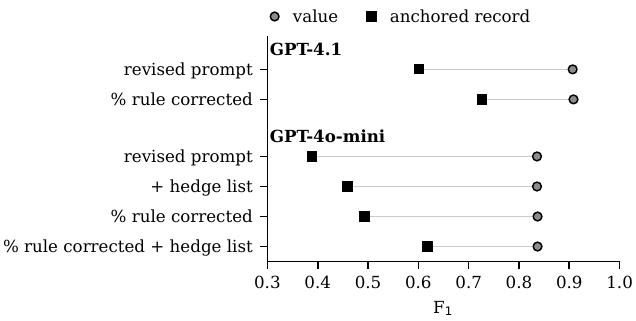}
\caption{Controlled rerun: value F$_1$ and anchored-record F$_1$
under each intervention. Record F$_1$ rises with each repair, while
value F$_1$ stays nearly constant.}
\label{fig:control}
\end{figure}

\paragraph{Controlled rerun.} We tested the two mechanisms together
in December 2026, running the task configuration again on one
snapshot per model with three versions of the prompt: the revised
prompt, the same prompt with only its percentage rule changed, and,
for GPT-4.1, the earlier prompt that produced the layer of
Sections~\ref{sec:results-gap} and~\ref{sec:results-binding}
(Table~\ref{tab:control}, Figure~\ref{fig:control}). The corrected
rule does what it was written to do: bare percent units fall from
1{,}165 to 2 for GPT-4.1 and from 1{,}469 to 98 for GPT-4o-mini. For
GPT-4.1, record F$_1$ rises from 0.601 to 0.727 ($+0.126$,
$[+0.103, +0.148]$). The gain is concentrated on percentages, with
no detectable change on other records, and value F$_1$ stays
between 0.904 and 0.908 across the three prompts. Under this
common snapshot and pipeline, the earlier and revised prompts
reproduce the difference between the earlier layer and the August
cell ($-0.106$, $[-0.128, -0.085]$), so the prompt revision is
sufficient to explain its size. For GPT-4o-mini the two
interventions form a $2 \times 2$ design. The corrected rule alone
raises record F$_1$ from 0.389 to 0.493, the modifier constraint
alone to 0.459, and both together to 0.618 ($+0.229$,
$[+0.201, +0.257]$), with value F$_1$ at 0.836 and 0.837. The joint
gain exceeds the sum of the separate gains by 0.055
($[+0.034, +0.077]$): a record must pass on every field, so
repairing the modifier pays off more once the unit is right. The
corrected rule costs GPT-4o-mini 0.031 on its other records. Reading
the modifier from the source text instead of filtering by the list
raises record F$_1$ further, to 0.644 for GPT-4o-mini and 0.740 for
GPT-4.1 (Appendix~\ref{app:repro}).

\begin{table}[t]
\centering
\small
\caption{Controlled rerun of the task configuration (December 2026,
one snapshot per model): value and anchored-record F$_1$, and
anchored-record F$_1$ on percentage and other records. \emph{\% rule}:
revised prompt with only the percentage rule corrected.
\emph{$+$ hedges}: the same output with modifiers limited to the 13
hedge phrases. Last row: the generic cell of August, for
comparison.}
\label{tab:control}
{\setlength{\tabcolsep}{2.3pt}
\begin{tabular}{@{}llcccc@{}}
\toprule
Model & Prompt & Value & Rec. & Pct. & Other \\
\midrule
GPT-4.1     & earlier            & 0.904 & 0.707 & 0.685 & 0.718 \\
GPT-4.1     & revised            & 0.907 & 0.601 & 0.336 & 0.726 \\
GPT-4.1     & \% rule            & 0.908 & 0.727 & 0.739 & 0.721 \\
\addlinespace
GPT-4o-mini & revised            & 0.836 & 0.389 & 0.099 & 0.533 \\
GPT-4o-mini & revised $+$ hedges & 0.836 & 0.459 & 0.135 & 0.619 \\
GPT-4o-mini & \% rule            & 0.837 & 0.493 & 0.476 & 0.502 \\
GPT-4o-mini & \% rule $+$ hedges & 0.837 & 0.618 & 0.616 & 0.620 \\
\addlinespace
GPT-4o-mini & generic pipeline   & 0.755 & 0.420 & 0.187 & 0.534 \\
\bottomrule
\end{tabular}}
\end{table}

\paragraph{System selection.} These failures can change which system
looks best. Among the six cells of August, value and record scores
order 3 of the 15 pairs differently (Kendall's $\tau = 0.60$;
Table~\ref{tab:pairs}), and in 2 of the 3 both marginal intervals
exclude zero. Both involve GPT-4o-mini under the task configuration:
against its own generic cell it gains 0.080 at value level
($[+0.064, +0.098]$) and loses 0.041 at record level
($[-0.070, -0.010]$). The December rerun, compared with the same
generic predictions, gives the same sign ($-0.031$,
$[-0.060, -0.002]$), and with both repairs the task configuration
leads by 0.198. The reversal was not a prespecified hypothesis, and
its support is limited: with simultaneous intervals over all
contrasts only a cross-model pair remains supported, on the 70 blind
excerpts the difference is negative under both references but
inconclusive, and it disappears under exact string equality of
units, though not under a token-based unit rule
(Appendix~\ref{app:repro}).

\subsection{References, models, and corpora (RQ3)}
\label{sec:results-generality}

\paragraph{References.} Against the blind gold, the GPT-4.1 layer
reaches value-level F$_1$ 0.922 and semantic-record F$_1$ 0.665
($[0.593, 0.739]$), against 0.928 and 0.680 ($[0.596, 0.754]$) on
the same excerpts under the original reference. The paired
difference between the two references is $-0.015$
($[-0.066, +0.038]$) at record level: small, with an interval that
allows about five points either way. With the v1 event class
included it is $+0.106$ ($[+0.006, +0.206]$), so the earlier
sensitivity to the reference came from that label. Under the strict
policy, the two blind annotators reach record F$_1$ of 0.78 and 0.73
against the curated gold and the model 0.66. These are not a human
ceiling, because the annotators' own work shaped the gold.

\paragraph{Models.} Ten models run on one external flash update
show the same gap: nine lose between 0.13 and 0.22 F$_1$ from value
to anchored-record level (Appendix~\ref{app:models}).

\paragraph{Corpora, and what a number refers to.} The external
benchmark tests the extractor on complete operational documents
under a revised schema. Its prompt, schema, and model were fixed in
August 2026, before the benchmark was annotated. It holds 15 full
reports from five crises and six agencies
(Appendix~\ref{app:external}). Eight record
classes (casualties, displacement, affected population,
infrastructure impact, economic loss, funding, aid delivered, other)
replace the three v1 labels and come with explicit decision rules.
Three annotators, two per report, worked from the raw text without
pre-marked candidates. Before adjudication they found the same
quantities with detection F$_1$ 0.99 and chose the same class for
88.7\% of the 626 quantities both found (Cohen's $\kappa$ 0.85
pooled; 0.97 and 0.73 for the two annotator pairs).
Under the v1 labels the corresponding figure on HumSet excerpts was
44\%. The two settings differ in documents, context, and number of
classes, so the comparison does not isolate the effect of the class
definitions, but this inventory is applied consistently enough to
serve as a reference. Adjudication produced 633 gold records. A gold
record is found when a model item overlaps its span with the same
value (Appendix~\ref{app:repro}).

The pipeline (GPT-5) recovers the values
(Table~\ref{tab:external} in Appendix~\ref{app:external}): recall 0.899 ($[0.860, 0.927]$), precision
0.942. On recovered records the class is correct in 80.1\% of cases
and the unit in 79.8\%, and class and unit joint recall is 0.578
($[0.508, 0.669]$). The location string agrees with the gold for
57.6\% of recovered records, and requiring it as well drops joint
recall to 0.373 ($[0.255, 0.524]$). Most location failures are
omissions: the model names no location for 36.7\% of recovered
records. Our rule checks only the last-named unit of the gold
location, usually the country; requiring the whole gold location
changes joint recall only to 0.367.

Across documents, class and unit
joint recall ranges from 0.33 to 1.00
(Appendix~\ref{app:external}); the seven Melissa documents give
0.574 and the eight others 0.583. With a class that annotators can
apply, the model still files one recovered value in five under the
wrong class. The external
evaluation differs from the HumSet one in corpus, model, schema, and
scorer, so it shows the same kind of loss under a separate design
and does not replicate the size of the HumSet gap. The step the two
share, from value to value and unit, costs 13 F$_1$ points on HumSet
and 19 on the external reports.

\section{Discussion}
\label{sec:discussion}

Record-level scoring found three kinds of loss in this study, and
they call for different remedies. The first is an extraction error
in the narrow sense: a small model, free to fill the modifier field,
overpredicts it, and a constraint on the output repairs most of the
damage. The second is a mismatch between the extraction schema and
the evaluation schema: a prompt rule placed the percent sign in the
unit field, a reasonable representation that the reference does not
use, and correcting the rule restored the lost records. The third
lies in the reference itself: two experts assign the original event
classes differently for more than half of the mentions, and no
change to the extractor can repair that; the field had to be
redesigned and annotated again. Value-level scores were insensitive
to all three, and they remained virtually unchanged when the first
two were repaired. A
record-level score alone would not have told them apart either. What
separated them was the comparison of fields, the rescoring of saved
outputs, and the measurement of annotator agreement before a field
was scored.

Leaving the v1 event class out of the record was thus a decision
about the reference, not about the task. What a number refers to is
the most consequential field for humanitarian use, and the external
benchmark shows the model getting it wrong for one recovered value
in five under an inventory that annotators apply with high
agreement. The higher agreement under
the revised inventory suggests that such a field can be redesigned,
but a test of both inventories on the same excerpts is still needed.
The three sources of loss should be distinguishable in other
composite extractions, such as clinical measurements or financial
quantities; we have tested this in one domain and one language.

\section{Conclusion}
\label{sec:conclusion}

On 5{,}262 expert-annotated humanitarian quantities, a GPT-4.1
extractor that scores 0.91 on values scores 0.71 on records of
value, unit, modifier, and mention, and more than half of the
excerpts with a perfect value score contain a wrong record. Value
scores also conceal failures that can be found and repaired. Field
analysis traced the losses of the task configuration to an
overpredicted modifier field and to a prompt rule that conflicts
with the reference convention for percentages. Correcting the rule
raises the record F$_1$ of GPT-4.1 from 0.60 to 0.73, and with a
modifier constraint that of GPT-4o-mini from 0.39 to 0.62, while
value F$_1$ stays virtually unchanged. In some comparisons these
failures reverse the preferred configuration.
The original event classes proved too unreliable to score, so we
measured what a number refers to on 15 external reports with a class
inventory annotators agree on: nine of ten values recovered, 58\% of
the records with the right class and unit.
We recommend
evaluating structured extraction at the level of the records that
are used downstream, keeping field-level scores to diagnose failures
and guide interventions.

\section*{Limitations}
\label{sec:limitations}

The evaluation covers the English portion of HumSet; no quantitative
reference exists yet for the French and Spanish parts. On HumSet the
record does not include what a number refers to, because the v1
event label is unreliable; that field is evaluated only on the
15-report external benchmark, whose intervals are wide. The revised
class inventory was tested on different documents, with more
context, than the v1 labels, so its higher agreement cannot be
credited to the class definitions alone. Modifier omissions in the
reference were not audited by hand. We examine how the result
changes under different treatments of possibly missing modifiers:
the reversal holds when the additions flagged by our source-text
heuristic are accepted, but its interval reaches zero when every
added standard hedge is accepted. A manual audit of the added
modifiers is still missing. The reversal also depends on the unit rule: it holds under
containment and under a token-based variant, not under exact string
equality. It is one of two supported cases among 15 comparisons,
both involving the same cell, it was found in exploratory analysis,
and only the cross-model case survives simultaneous intervals. The
two configurations of the crossed experiment differ in prompt,
chunking, offset recovery, and the way modifiers are produced, so
their contrast is one between pipelines. The two interventions show
that each mechanism is sufficient to move the record score; they do
not show that nothing else differs. The corrected percentage rule
was written after we had seen the results on this benchmark, each
control run is a single run, and the snapshot of the earlier GPT-4.1
layer was not recorded, although the earlier prompt reproduces its
scores on the current snapshot. Whether analysts would
accept or reject individual records is not measured. For annotations
produced without character offsets, positions were recovered by
post-hoc alignment, which has its own errors. Parts of the pipeline
were developed while inspecting the benchmark we evaluate on, so the
full-corpus numbers are best read as development-set results. The
blind set gives an independent reference for excerpts the pipeline
had already seen, and the external benchmark was annotated after the
freeze; both are small. Excerpts are the resampling unit on HumSet,
and several excerpts can come from the same source report, which the
release metadata does not identify; intervals may therefore be
slightly narrow. The external scorer is value-anchored and more
lenient than the staircase matcher, its location rule is a string
containment check, and only one pipeline has been run on the
external set, so cross-model comparisons there remain open.

\section*{Ethics Statement}

The documents we annotate and evaluate are public humanitarian
reports released through HumSet and ReliefWeb. They report aggregate
figures about affected populations; the only personal data in them
are the names and contact details of agency staff that the
publishers print in some reports.
We thank the annotators and reviewers, who took part voluntarily.
The extraction
pipeline is an evaluation subject, not a deployed system: its
output was never used to inform humanitarian decisions, and the
benchmark keeps the human reference free of model
output precisely so that such systems can be assessed before they
are used.
The report texts remain under the terms of their publishers.
An extraction error
in this domain can misstate the number of people in need, which is
why we argue for record-level evaluation.

\section*{Acknowledgements}

We thank Tom\'as Agust\'{\i}n Castro for contributing to the early
stages of this work. We are also grateful to all the annotators for
their careful and patient work, without which this study would not
have been possible. 

K.K. and Y.M. acknowledge financial support from the Lagrange
Project of the Institute for Scientific Interchange Foundation (ISI
Foundation) funded by Fondazione Cassa di Risparmio di Torino
(Fondazione CRT). K.K. thanks AECID (Spanish Agency for
International Development Cooperation) for their support to data
innovation and Frontier Data Technologies through UNICEF's Frontier
Data Network.

\bibliographystyle{acl_natbib}
\bibliography{biblio}

\appendix

\section{Benchmark correction pipeline and interface}
\label{app:interface}

\begin{figure*}[h]
\centering
\begin{tikzpicture}[
  font=\scriptsize,
  >={Stealth[length=1.6mm,width=1.3mm]},
  box/.style={draw, line width=0.5pt, align=center, inner sep=3pt,
              minimum height=7mm, text width=22mm, fill=white},
  arr/.style={->, line width=0.5pt},
  dsh/.style={arr, dashed, dash pattern=on 1.6pt off 1.3pt},
  joint/.style={draw, circle, minimum size=1.7mm, inner sep=0pt, fill=white},
  glab/.style={font=\scriptsize\bfseries\itshape, text=green!35!black},
  note/.style={font=\tiny\itshape, text=green!35!black},
]
\node[box, text width=23mm] (gt)  {Ground truth\\\textcolor{blue!60!black}{HumSet spans}};
\node[box, text width=23mm, below=3mm of gt] (llm) {Model output\\\textcolor{violet!70!black}{LLM spans}};
\coordinate (in) at ($(gt.east)!0.5!(llm.east)$);
\node[joint, right=5mm of in] (j) {};
\draw[line width=0.5pt] (gt.east)  -| (j.north);
\draw[line width=0.5pt] (llm.east) -| (j.south);

\node[box, right=5mm of j, text width=19mm] (align) {Span-level\\alignment};
\draw[arr] (j) -- (align);

\node[box, right=9mm of align, yshift=8mm,  text width=27mm] (auto)
  {Auto-resolve\\[1pt]{\tiny\itshape GT-only keep / model-only drop}};
\node[box, right=9mm of align, yshift=-8mm, text width=27mm] (rev)
  {Human review\\[1pt]{\tiny\itshape GT vs.\ model conflicts}};
\draw[arr] (align.east) -- ++(4mm,0) |- (auto.west);
\draw[arr] (align.east) -- ++(4mm,0) |- (rev.west);

\begin{scope}[on background layer]
  \node[draw=green!45!black, line width=0.5pt, fill=green!8,
        inner sep=3.5mm, fit=(auto)(rev)] (grp) {};
\end{scope}
\node[glab, above=0.3mm of grp.north] {Conflict resolution};

\coordinate (m) at ($(auto.east)!0.5!(rev.east)$);
\node[box, right=7mm of m, text width=21mm] (dedup) {Compound-quantity\\deduplication};
\node[box, right=7mm of dedup, text width=18mm, fill=green!14,
      draw=green!45!black] (out) {Corrected\\layer};
\draw[arr] (auto.east) -| ($(m)+(5mm,0)$) -- (dedup.west);
\draw[arr] (rev.east)  -| ($(m)+(5mm,0)$) -- (dedup.west);
\draw[arr] (dedup) -- (out);

\node[box, below=8mm of rev, text width=31mm] (flag)
  {Flagged: unaligned pair,\\possible new sample};
\draw[arr] (rev.south) -- (flag.north);
\draw[dsh] (flag.west) -| (align.south)
  node[note, pos=0.65, right=1mm, anchor=west] {Second annotation round};
\end{tikzpicture}
\caption{Correction pipeline. GT and LLM annotations are span-aligned; unambiguous
one-sided events are auto-resolved and conflicting pairs go to human review.
Reviewed events pass through compound-quantity deduplication into the corrected
layer; unusable pairs are flagged for a second annotation round and folded back in.}
\label{fig:pipeline}
\end{figure*}
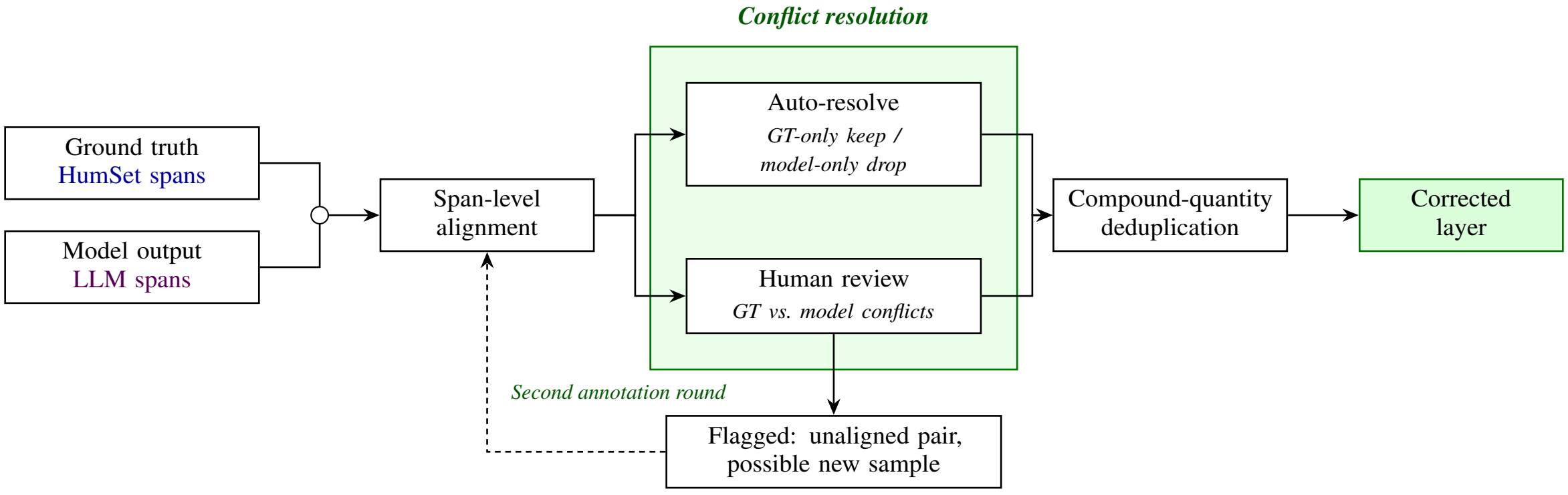

\begin{figure*}[h]
\centering
\includegraphics[width=12cm]{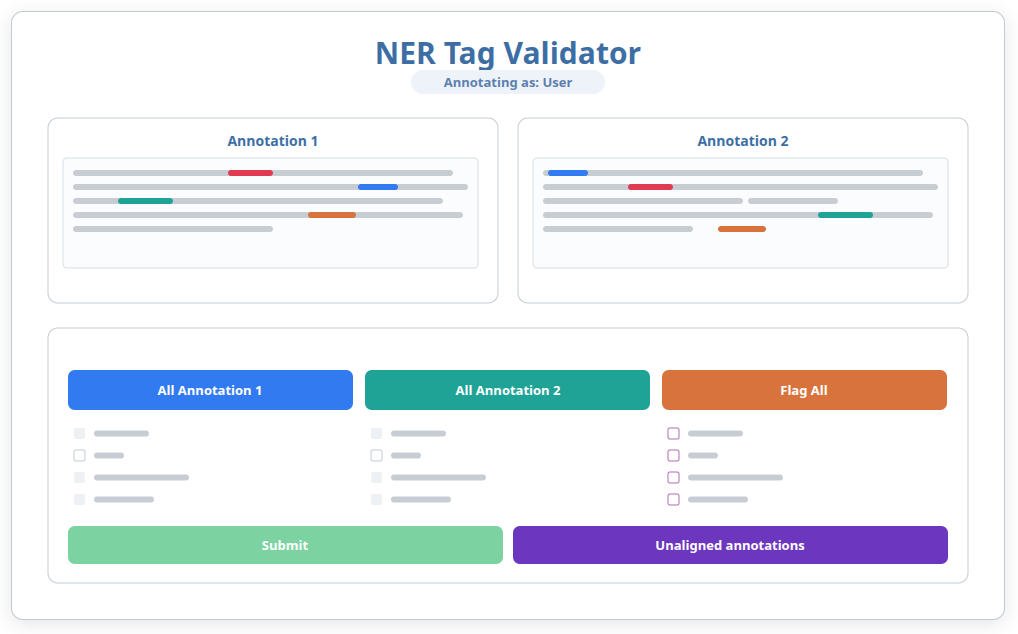}
\caption{The adjudication interface used to correct the reference annotations.}
\label{fig:schema}
\end{figure*}

Figure~\ref{fig:pipeline} shows the correction pipeline of
Section~\ref{sec:architecture} and Figure~\ref{fig:schema} the
QuanReview review interface used to adjudicate its conflicting
pairs. Eight reviewers from two institutions adjudicated the
conflicts (Fleiss' $\kappa$~\citep{fleiss1971kappa} 0.624 on an
overlap subset, 0.720 on pairs no reviewer flagged). We audited the
automatic routes by hand, on 60 sampled records per route and 15
fully auto-merged documents. The automatically kept exact matches
were correct in 87\% of cases, but the reference-only records kept
by policy were valid as they stand in only 23\%, and 53\% of the
dropped model-only records were genuine facts that the reference
misses; 5 of the 15 auto-merged documents were correct in every
record.

\section{External model diagnostic}
\label{app:models}

Table~\ref{tab:models} reports value, semantic-record,
anchored-record, and exact-provenance F$_1$ for ten models on the
external flash update, under the record definition of
Section~\ref{sec:staircase}. All ten were run in the generic
configuration; model names in the table are API identifiers, and
differences quoted in the text are computed before rounding
(GPT-4.1-nano, with 18 predictions for 74 reference records, loses
0.04). The value and record rankings mostly agree (2 of 45 pairs
differ, Kendall's $\tau = 0.91$). This is a single-document,
exploratory comparison.

\begin{table}[h]
\centering
\small
\caption{Value, semantic-record, anchored-record, and exact-provenance
F$_1$ on the external flash update, per model ($n$ = predictions;
74 references). Single-document diagnostic.}
\label{tab:models}
{\setlength{\tabcolsep}{3.5pt}
\begin{tabular}{@{}lrcccc@{}}
\toprule
Model & $n$ & Value & Sem. & Anch. & Exact \\
\midrule
gpt-5                  & 74 & 0.91 & 0.76 & 0.74 & 0.73 \\
gemini-3.1-pro-preview & 74 & 0.89 & 0.73 & 0.72 & 0.70 \\
gpt-4.1                & 68 & 0.89 & 0.70 & 0.69 & 0.66 \\
gemini-3.7-flash       & 63 & 0.86 & 0.69 & 0.67 & 0.66 \\
gpt-4o                 & 69 & 0.83 & 0.64 & 0.62 & 0.60 \\
gpt-4o-mini            & 71 & 0.81 & 0.63 & 0.62 & 0.57 \\
gpt-5-mini             & 58 & 0.77 & 0.62 & 0.61 & 0.59 \\
gpt-5-nano             & 80 & 0.75 & 0.58 & 0.53 & 0.49 \\
gpt-4.1-mini           & 60 & 0.73 & 0.61 & 0.60 & 0.60 \\
gpt-4.1-nano           & 18 & 0.33 & 0.30 & 0.28 & 0.26 \\
\bottomrule
\end{tabular}}
\end{table}

\section{Staircase and attribution details}
\label{app:staircase}

\begin{figure}[h]
\centering
\includegraphics[width=0.8\columnwidth]{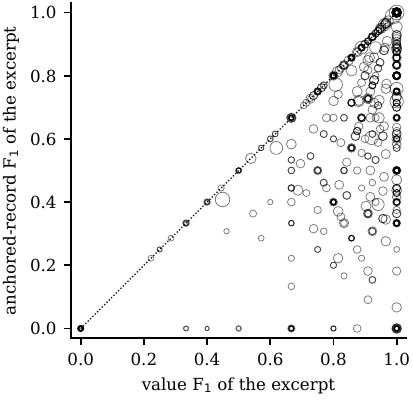}
\caption{Value F$_1$ against anchored-record F$_1$ for the 748
excerpts with at least one reference record (GPT-4.1 layer; marker
size grows with the number of reference records). Points on the
diagonal have no gap. Spearman's $\rho = 0.54$. Of the 349 excerpts
with a perfect value score, 191 contain a wrong record: 37\% of
those with one or two reference records, and 54 to 60\% of the
longer ones.}
\label{fig:excerpts}
\end{figure}

Table~\ref{tab:staircase-humset} reports the full staircase on
HumSet under both missing-field policies, with the v1 event class as
a separate diagnostic step, and Figure~\ref{fig:excerpts} the value
and record scores of the individual excerpts.

\paragraph{The two decompositions.} Both use the Shapley value over
a set of criteria $C$. For a set of matched pairs and a subset
$S \subseteq C$, let $v(S)$ be the number of pairs that satisfy every
criterion in $S$. The share of criterion $c$ is
\[
\phi_c = \sum_{S \subseteq C \setminus \{c\}}
w_S\,\bigl[v(S) - v(S \cup \{c\})\bigr],
\]
with $w_S = |S|!\,(|C|-|S|-1)!\,/\,|C|!$, so a pair that fails two criteria is split between them, and the
shares sum to the number of pairs that fail at least one criterion.
The \emph{gap decomposition} of Section~\ref{sec:results-binding}
takes the value-matched pairs and $C$ = \{unit, modifier,
anchoring\}. Multiplied by $2/(N_{\mathrm{ref}}+N_{\mathrm{pred}})$,
its shares sum to the difference between value-level and
anchored-record F$_1$ (19.6 points: unit 12.3, modifier 6.0,
anchoring 1.2; the rounded shares add up to 19.5). The \emph{total-loss decomposition} takes all
matched pairs and $C$ = \{value, unit, modifier\}, and adds three
components outside the Shapley computation: records with no eligible
counterpart (unmatched), semantically correct pairs whose spans do
not overlap (localisation), and overlapping pairs whose spans are
not identical (boundary). On the recall side, under the primary
policy, it gives unit 12.2, unmatched 9.7, modifier 6.1, boundary
5.1, value 1.4, and localisation 1.0 points of a 35.5-point total;
the precision side is similar (unit 12.7, modifier 6.3, unmatched
6.0 of 32.9). With the v1 event class added as a fourth semantic
criterion, the recall loss is 62.3 points, of which 32.2 fall on the
event class. The differences on that label run in one direction.
Among value-matched records with a reference label, 44.6\% carry a
different class (1{,}831 of 4{,}103), and the two most common
differences assign the people-impact class to quantities the
reference files as other impacts (904) or as assistance (458). In
the subset whose reference unit names people, children, households,
or families ($n{=}1{,}331$), 61.5\% differ, and 94\% of those
differences point into the people-impact class.

\begin{table}[H]
\centering
\small
\caption{Staircase F$_1$ for the GPT-4.1 layer on HumSet.}
\label{tab:staircase-humset}
\begin{tabular}{lcc}
\toprule
Cumulative criterion & primary & strict \\
\midrule
value match        & 0.905 & 0.905 \\
$+$ unit           & 0.777 & 0.693 \\
$+$ modifier       & 0.720 & 0.642 \\
$+$ span overlap   & 0.710 & 0.633 \\
exact span         & 0.658 & 0.590 \\
\addlinespace
\emph{value $+$ v1 event $+$ unit $+$ modifier} & 0.423 & 0.298 \\
\emph{$+$ span overlap} & 0.416 & 0.294 \\
\bottomrule
\end{tabular}
\end{table}

\section{External benchmark: per-report results}
\label{app:external}

Table~\ref{tab:perreport} gives gold counts, value recall, class and
unit joint recall, and joint recall including location per external
report. The as-of date is not part of either joint score.
Annotators worked from the raw reports, each under a separate
account and with no pre-marked candidates. One annotator covered all
15 reports and the other two shared the role of second annotator;
class agreement before adjudication is 97.5\% ($\kappa$ 0.97, 314
quantities) for one pair and 79.8\% ($\kappa$ 0.73, 312 quantities)
for the other. The residual class \emph{other} holds 96 of the 633
gold records (15\%).

\begin{table}[h]
\centering
\small
\caption{External benchmark, GPT-5 pipeline: gold records recovered
under cumulative criteria (633 gold records, 604 scored
predictions).}
\label{tab:external}
{\setlength{\tabcolsep}{4pt}
\begin{tabular}{@{}lrcc@{}}
\toprule
Criterion & Correct & Recall & F$_1$ \\
\midrule
Value          & 569 & 0.899 & 0.920 \\
$+$ unit       & 454 & 0.717 & 0.734 \\
$+$ class      & 366 & 0.578 & 0.592 \\
$+$ location   & 236 & 0.373 & 0.382 \\
\bottomrule
\end{tabular}}
\end{table}

\begin{table}[H]
\centering
\small
\caption{Per-report external results (GPT-5): gold records, value
recall, class--unit joint recall, and joint recall including
location.}
\label{tab:perreport}
{\setlength{\tabcolsep}{2.5pt}
\begin{tabular}{@{}lrccc@{}}
\toprule
Report & Gold & Value & Class$+$unit & $+$loc \\
\midrule
OCHA Freddy FU1        & 9   & 0.89 & 0.89 & 0.78 \\
WFP Freddy SR1         & 6   & 1.00 & 0.67 & 0.67 \\
OCHA Freddy FU2        & 8   & 1.00 & 1.00 & 1.00 \\
OCHA Freddy FU4        & 33  & 0.85 & 0.73 & 0.73 \\
IFRC Freddy DREF       & 58  & 0.86 & 0.52 & 0.10 \\
UNICEF Melissa SR1     & 14  & 0.93 & 0.79 & 0.79 \\
IFRC Melissa DREF      & 36  & 0.83 & 0.69 & 0.25 \\
OCHA Melissa FU1       & 40  & 0.95 & 0.78 & 0.65 \\
PAHO Melissa SR1       & 40  & 0.73 & 0.33 & 0.25 \\
OCHA Melissa FU3       & 74  & 0.95 & 0.66 & 0.62 \\
CDEMA Melissa SR6      & 12  & 0.83 & 0.42 & 0.33 \\
OCHA Pakistan SR2      & 85  & 0.92 & 0.45 & 0.36 \\
UNICEF Melissa SR7     & 103 & 0.95 & 0.48 & 0.15 \\
OCHA Colombia EQ FU4   & 45  & 0.93 & 0.76 & 0.53 \\
UNICEF Nigeria cholera & 70  & 0.87 & 0.53 & 0.16 \\
\bottomrule
\end{tabular}}
\end{table}

\section{Reproducibility}
\label{app:repro}

\paragraph{Models and runs.} The six cells of the crossed experiment
use the OpenAI API with the model identifiers \texttt{gpt-5},
\texttt{gpt-4.1}, and \texttt{gpt-4o-mini}. The \emph{task}
configuration sends the benchmark's task-specific prompt (schema
definitions, span rules, modifier and currency handling) in one chat
call per excerpt, at temperature 0 where the model exposes it. The
model returns a JSON list of records without offsets, and character
offsets are recovered by a dynamic-programming aligner. The
\emph{generic} configuration runs LangExtract 1.6.0 with the prompt
and few-shot example of a general extractor for humanitarian
situation reports, which has its own category inventory and returns
native character offsets. A fixed adapter maps its output to the
benchmark fields: the modifier is taken from a list of 13 hedge
phrases at the start of the extracted value, and the unit from the
extractor's unit attribute. The few-shot example is written in the
style of a Hurricane Melissa situation report, which is why the
external results are also given separately for the Melissa reports
and the others. The six cells ran in August 2026 on the then-current
snapshots. The ten-model diagnostic of
Appendix~\ref{app:models} runs the generic configuration, with the
Google API for the two Gemini models. The original extraction layer
was produced in spring 2026 by an earlier version of the task
configuration: GPT-4.1 at temperature 0 over sentence-chunked
excerpts, with an earlier prompt.
Its exact snapshot identifier was not recorded, so its scores can be
recomputed from the saved output but the output cannot be
regenerated. The August prompt differs from the earlier one in three
rules about field boundaries: modifiers and units must not be inside
the quantity span, a range is two annotations, and the example units
include ``US\$'' and ``per cent''.
Section~\ref{sec:results-models} traces the difference between the
two GPT-4.1 outputs (anchored F$_1$ 0.71 against 0.60) to the last
of these. The control runs of December 2026 use the task
configuration unchanged, on the snapshots the API reported as
\texttt{gpt-4.1-2025-04-14} and \texttt{gpt-4o-mini-2024-07-18}, with three prompts: the revised
prompt, the revised prompt with the percentage rule corrected, and
(GPT-4.1 only) the earlier prompt. The corrected prompt removes
``per cent'' from the example units and adds one rule: a percentage
keeps its percent sign or word inside the quantity, and its unit is
the population or entity the percentage applies to, or is omitted if
that cannot be identified.

\begin{table}[h]
\centering
\small
\caption{Crossed model $\times$ configuration experiment on the full
evaluation set (F$_1$). All six cells use August 2026 model
snapshots and, in the task configuration, a later version of the
task prompt than the GPT-4.1 layer of Table~\ref{tab:gap}.}
\label{tab:corpus-models}
{\setlength{\tabcolsep}{3.5pt}
\begin{tabular}{@{}llcccc@{}}
\toprule
Model & Config. & Value & Sem. & Anch. & Exact \\
\midrule
GPT-5       & task    & 0.914 & 0.600 & 0.590 & 0.517 \\
GPT-5       & generic & 0.858 & 0.556 & 0.555 & 0.507 \\
GPT-4.1     & task    & 0.907 & 0.624 & 0.603 & 0.515 \\
GPT-4.1     & generic & 0.792 & 0.512 & 0.503 & 0.434 \\
GPT-4o-mini & task    & 0.835 & 0.411 & 0.379 & 0.346 \\
GPT-4o-mini & generic & 0.755 & 0.432 & 0.420 & 0.377 \\
\bottomrule
\end{tabular}}
\end{table}

\begin{figure}[h]
\centering
\includegraphics[width=0.82\columnwidth]{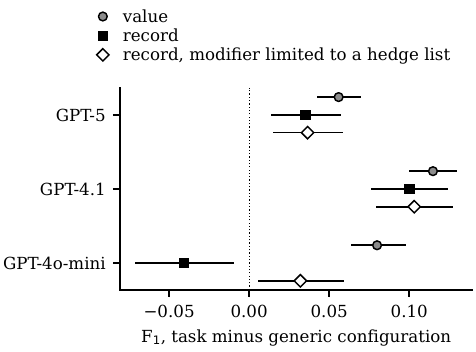}
\caption{August cells: task minus generic configuration, per model,
at value and anchored-record level, with 95\% paired bootstrap
intervals. The third marker rescores the same outputs keeping a
predicted modifier only if it is one of 13 standard hedge phrases.}
\label{fig:contrast}
\end{figure}

\paragraph{Crossed experiment.} Table~\ref{tab:corpus-models} gives
the six cells and Figure~\ref{fig:contrast} the contrast between
the two configurations. Under the generic pipeline GPT-5 leads GPT-4.1 at
value level ($+0.067$) and at record level ($+0.052$,
$[+0.029, +0.074]$); under the task configuration the paired
differences are inconclusive at both levels. The task configuration helps GPT-4.1
(record $+0.100$, $[+0.077, +0.123]$) and GPT-5 ($+0.035$,
$[+0.014, +0.057]$). For GPT-4o-mini the value gain and the record
loss have opposite signs in 99.5\% of resamples. GPT-4o-mini under
the task configuration attaches a modifier to 31.3\% of its
value-matched records, where the reference has one for 11.2\% of
records; the generic pipeline adds a modifier to 2.3 to 2.6\% of
unqualified quantities. Of the 945 modifiers GPT-4o-mini adds, 222
are standard hedge phrases, and 60 of those stand directly before
the number in the source text; another 50 are other words that the
reference uses as modifiers elsewhere and that directly precede the
number. Of the 363 records broken through the modifier, 333 are
additions. The newly found values fare no better: only 334 of the
771 arrive as complete records.

\paragraph{Control runs.} Table~\ref{tab:control} gives the scores.
Paired differences on the same snapshot (2{,}000 excerpt
resamples): for GPT-4.1, percentage rule corrected minus revised
prompt, value $+0.002$ ($[-0.002, +0.006]$), anchored record
$+0.126$ ($[+0.103, +0.148]$), percentages $+0.402$
($[+0.355, +0.451]$), other records $-0.005$ ($[-0.019, +0.008]$);
earlier prompt in December minus the spring layer $-0.002$
($[-0.015, +0.009]$); revised prompt in December minus the August
cell $-0.002$ ($[-0.014, +0.010]$). The historical layer also
differed in segmentation and possibly in snapshot, which the rerun
cannot exclude as further, offsetting influences. For GPT-4o-mini,
percentage rule corrected minus revised prompt, value $+0.001$
($[-0.005, +0.006]$), anchored record $+0.104$ ($[+0.075, +0.134]$;
percentages $+0.378$, other records $-0.031$, $[-0.056, -0.006]$);
the modifier constraint alone $+0.070$ ($[+0.056, +0.085]$); revised
prompt in December minus the August cell $+0.010$
($[-0.002, +0.022]$). In the $2 \times 2$ design all four conditions
are resampled together. Reading the modifier from the source text
instead of filtering by the list gives GPT-4o-mini 0.644 with the
corrected rule ($+0.255$ over the revised prompt,
$[+0.226, +0.283]$; interaction $+0.068$, $[+0.047, +0.089]$) and
GPT-4.1 0.740. For GPT-4.1, on top of the corrected rule the list
adds 0.005 ($[+0.003, +0.008]$) and the source-text rule 0.013
($[+0.008, +0.018]$). Comparisons with the generic cell reuse its August
predictions: the revised prompt gives $-0.031$
($[-0.060, -0.002]$), the corrected rule $+0.073$
($[+0.035, +0.109]$), and the corrected rule with the modifier
constraint $+0.198$ ($[+0.165, +0.229]$). Against the August task
cells of the larger models, the corrected and constrained
GPT-4o-mini output differs in record F$_1$ by $+0.028$
($[-0.003, +0.060]$, GPT-5) and $+0.015$ ($[-0.014, +0.043]$,
GPT-4.1), with value F$_1$ lower by 0.077 and 0.070.

\paragraph{Percentages.} Of the 5{,}262 reference records, 1{,}639
are percentages, and none has a bare percent sign or word as its
unit. A reference record counts as a percentage if its quantity text
contains a percent sign or word; a matched prediction belongs to the
group of its reference record, and an unmatched prediction is
assigned by its own text. The earlier GPT-4.1 layer follows that convention (26 such
units in 5{,}058 predictions). Under the revised task prompt the
three models give a bare percent as the unit in 1{,}081 to 1{,}546
predictions, and the generic pipeline in 803 to 1{,}114. On
percentage records, record recall is 0.68 in the earlier layer and
between 0.08 and 0.35 in the six cells. Between the two GPT-4.1
outputs, 705 records are complete in the earlier one and broken in
the later (482 of them with a bare percent as the later unit),
against 157 the other way. The GPT-4o-mini reversal is
concentrated in the percentage records ($-0.099$,
$[-0.134, -0.065]$, against $-0.010$, $[-0.048, +0.028]$, on the
others), where 482 of its 945 added modifiers fall; with the
13-phrase constraint it is $-0.062$ on percentage records and
$+0.080$ on the others, and the difference between the two effects
is $-0.141$ ($[-0.186, -0.096]$). In absolute terms the GPT-4o-mini
task cell scores 0.088 on percentage records (generic 0.187) and
0.523 on the others (generic 0.534). Between the two GPT-4.1
outputs of August and spring, the whole difference sits on
percentage records (0.345 against 0.679; other records 0.726 against
0.724).

\paragraph{Rescoring variants and all pairs.} The variants of
Table~\ref{tab:intervention} change only how the modifier criterion
is computed on the saved outputs; the alignment is the same in all
of them, because the pairing score does not use the modifier.
\emph{13 hedge phrases only}: a predicted modifier outside the list
is treated as absent. \emph{Same text rule}: for both
configurations, the modifier is the hedge phrase, if any, that
directly precedes the predicted number in the source text.
\emph{Not scored}: the modifier criterion is always met, which is
also what an oracle modifier would give. Dropping every predicted
modifier gives $+0.043$ ($[+0.016, +0.069]$). Accepting only the 222
added standard hedges, wherever they stand, gives $-0.029$
($[-0.059, +0.002]$), and accepting every added modifier $+0.046$.
With the 13-phrase constraint, 2 of the 15 pairs are still ordered
differently by value and by record, one of them with both intervals
excluding zero (GPT-4.1 generic against GPT-4o-mini task: value
$+0.043$, record $-0.051$, $[-0.076, -0.027]$).
Against GPT-4.1 under the generic pipeline, GPT-4o-mini under the
task configuration leads by 0.043 at value level and trails by 0.124
at record level. On the 70 blind excerpts the value gain of
GPT-4o-mini over its generic cell holds against both references
($+0.060$ and $+0.059$) and the record-level difference is $-0.044$
($[-0.129, +0.045]$) against the original reference and $-0.026$
($[-0.107, +0.059]$) against the blind gold. Treating as correct the
110 additions that the source-text heuristic flags as possible
reference omissions gives $-0.035$ ($[-0.064, -0.005]$).
Table~\ref{tab:pairs} lists the 15 pairs as extracted. Its
intervals, like those in the text, are marginal 95\% intervals with
no adjustment for the number of comparisons. Simultaneous intervals
over all 30 contrasts (15 pairs at two levels, from the bootstrap
distribution of the largest standardised deviation; critical value
3.02) leave the reversal between GPT-4.1 generic and GPT-4o-mini
task supported (record $-0.124$, $[-0.168, -0.080]$); the record
loss of GPT-4o-mini against its own generic cell becomes $-0.041$
($[-0.086, +0.005]$). Selection regret is the record F$_1$ of the
best record system minus that of the system chosen by value F$_1$,
with both selections made on the full corpus and held fixed in the
bootstrap. It describes this sample and is not an estimate of the
loss on unseen documents.

\begin{table}[h]
\centering
\small
\caption{GPT-4o-mini: anchored-record F$_1$ of the two
configurations when the saved outputs are rescored with the modifier
handled in different ways. Value F$_1$ is unaffected ($+0.080$).}
\label{tab:intervention}
{\setlength{\tabcolsep}{2.5pt}
\begin{tabular}{@{}lccl@{}}
\toprule
Modifier & Task & Gen. & $\Delta$ \\
\midrule
as extracted         & .379 & .420 & $-.041$ {\scriptsize$[-.070, -.010]$} \\
13 hedges only       & .452 & .420 & $+.032$ {\scriptsize$[+.006, +.059]$} \\
same text rule       & .469 & .423 & $+.045$ {\scriptsize$[+.019, +.072]$} \\
not scored           & .497 & .448 & $+.049$ {\scriptsize$[+.023, +.076]$} \\
\bottomrule
\end{tabular}}
\end{table}

\paragraph{The modifier field under each treatment.}
Table~\ref{tab:intervention} compares the two GPT-4o-mini cells of
August under each treatment, and Table~\ref{tab:modmetrics}
separates two effects of constraining the modifier. Suppressing every predicted modifier already raises
anchored-record F$_1$ from 0.379 to 0.436, at the cost of every
record whose reference has a modifier, so most of the gain of the
13-phrase list comes from removing false additions. The list keeps
236 of the 253 correct modifiers while cutting the additions from
945 to 222. The text rule is the only treatment that also recovers
more true modifiers: modifier recall rises from 0.62 to 0.73, and
record recall on quantities with a reference modifier from 0.32 to
0.38. Within the task configuration the gains in anchored-record
F$_1$ are $+0.057$ ($[+0.039, +0.076]$) for suppression, $+0.073$
($[+0.058, +0.088]$) for the list, and $+0.090$
($[+0.074, +0.106]$) for the text rule.

\begin{table}[h]
\centering
\small
\caption{GPT-4o-mini, task configuration: the modifier field on
value-matched records under each treatment. P and R: precision and
recall of predicted modifiers. Added: share of unqualified reference
quantities that receive a modifier. Last two columns: anchored-record
recall on reference records with and without a modifier.}
\label{tab:modmetrics}
{\setlength{\tabcolsep}{2.5pt}
\begin{tabular}{@{}lcccccc@{}}
\toprule
Treatment & P & R & Added & Rec.\ F$_1$ & with & without \\
\midrule
as extracted   & 0.21 & 0.62 & 26.9\% & 0.379 & 0.32 & 0.34 \\
none predicted & --   & 0.00 & 0.0\%  & 0.436 & 0.00 & 0.44 \\
13 hedges only & 0.51 & 0.58 & 6.3\%  & 0.452 & 0.30 & 0.42 \\
same text rule & 0.75 & 0.73 & 2.7\%  & 0.469 & 0.38 & 0.42 \\
\bottomrule
\end{tabular}}
\end{table}

\begin{table}[h]
\centering
\small
\caption{All 15 pairs of the six cells: second minus first, value
and anchored-record F$_1$ (paired excerpt bootstrap, 2{,}000
resamples). T: task, G: generic. $^\dagger$ orderings differ;
$^\ddagger$ orderings differ and both intervals exclude zero.}
\label{tab:pairs}
{\setlength{\tabcolsep}{3pt}
\begin{tabular}{@{}llrr@{}}
\toprule
First & Second & $\Delta$ value & $\Delta$ record \\
\midrule
5 T    & 5 G      & $-0.056$ & $-0.035$ \\
5 T    & 4.1 T    & $-0.008$ & $+0.013^\dagger$ \\
5 T    & 4.1 G    & $-0.122$ & $-0.087$ \\
5 T    & mini T   & $-0.080$ & $-0.211$ \\
5 T    & mini G   & $-0.160$ & $-0.170$ \\
5 G    & 4.1 T    & $+0.048$ & $+0.049$ \\
5 G    & 4.1 G    & $-0.067$ & $-0.052$ \\
5 G    & mini T   & $-0.024$ & $-0.176$ \\
5 G    & mini G   & $-0.104$ & $-0.135$ \\
4.1 T  & 4.1 G    & $-0.115$ & $-0.100$ \\
4.1 T  & mini T   & $-0.072$ & $-0.224$ \\
4.1 T  & mini G   & $-0.152$ & $-0.184$ \\
4.1 G  & mini T   & $+0.043$ & $-0.124^\ddagger$ \\
4.1 G  & mini G   & $-0.037$ & $-0.083$ \\
mini T & mini G   & $-0.080$ & $+0.041^\ddagger$ \\
\bottomrule
\end{tabular}}
\end{table}

\paragraph{Normalisation and matching.} Values are normalised by
stripping currency symbols and percent signs, reading digit groups,
number words, and scale words (``US\$74 million'' $\rightarrow$
74{,}000{,}000; ``41 per cent'' $\rightarrow$ 41). A range is
represented by its span text and normalises to its first number, so
``500--600'' matches a prediction of 500; ranges with explicit
bounds are a schema-v2 feature. Units compare by case-insensitive
equality or containment: ``people'' matches ``people affected'',
``USD'' matches ``USD million''; ``families'' does not match
``households'', and ``children'' does not match ``people''.
Modifiers must match after lowercasing; an absent reference modifier
is read as an unqualified quantity, and any predicted modifier
counts as an error. The reference has 591 modifiers of 82 distinct
forms: 227 lower bounds (\emph{more than}, \emph{over}, \emph{at
least}), 194 approximations (\emph{about}, \emph{nearly},
\emph{around}), 35 upper bounds (\emph{under}, \emph{less than}),
and 135 others (\emph{between}, \emph{only}, \emph{average of}). Word-form values that do not parse (``dozens'') match only
on identical text. The matcher is the exact Hungarian assignment of
Section~\ref{sec:staircase}; relative to a surface-form-first greedy
matcher it changes 1.5\% of pairs and moves headline F$_1$ by less
than 0.01.

\paragraph{Sensitivity to the matching rules.} With whole-token
containment that keeps rates apart (``people'' does not match
``people per household''), anchored-record F$_1$ of the GPT-4.1
layer is 0.699 instead of 0.710 and the GPT-4o-mini reversal is
unchanged ($-0.042$, $[-0.072, -0.013]$). With exact string equality
after normalisation, a rule that rejects ``people'' against ``people
affected'', the headline falls to 0.561 and the two GPT-4o-mini
cells tie ($0.000$, $[-0.024, +0.025]$): the generic pipeline, whose
units are shorter, loses more under that rule. The reference writes
44 of its 5{,}262 quantities as ranges; without them the headline is
0.907 at value level and 0.711 at record level, and the reversal is
$-0.040$ ($[-0.070, -0.009]$). A value-only baseline that ignores
positions altogether, matching the multiset of normalised values in
each excerpt, gives the GPT-4.1 layer 0.916 instead of 0.905, so the
value-level comparator is not inflated by the matcher; under it the
GPT-4o-mini value gain is $+0.079$ ($[+0.063, +0.096]$). The direction of the estimated improvement from the modifier
treatments is the same under all three unit rules: with the
13-phrase list the difference
between the two GPT-4o-mini cells is $+0.026$ ($[+0.000, +0.052]$)
under the token rule and $+0.053$ ($[+0.032, +0.077]$) under exact
equality, and with the text rule $+0.040$ and $+0.065$. Of the 27 excerpts with an empty reference, 24
also have no prediction; all 27 are left out of the per-excerpt
distributions of Section~\ref{sec:results-gap}.

\paragraph{Audited-policy projection.} Records whose reference has a
unit are scored exactly. The 506 records without a reference unit
are projected from the 100-record audited sample of that stratum:
each sampled record counts as correct when its value and modifier
match and its unit passes the audited rule. The projection is
anchored to the full-corpus score under the primary policy. Its
interval resamples excerpts and audited rows together (2{,}000
draws), so it covers both corpus sampling and the uncertainty of the
audit adjustment; resampling the audited rows alone, with the corpus
score held fixed, gives $[0.689, 0.705]$. The
event-missing stratum of the audit feeds only the diagnostic of
Section~\ref{sec:results-binding}.

\paragraph{External scorer.} One model item can satisfy at most one
gold record. A gold record is found when an item's verbatim span,
located in the document text (exact, then whitespace-insensitive,
nearest occurrence to the model's own offset), overlaps the gold
span and carries the gold value or the upper bound of a gold range.
The location criterion is containment of the last-named unit of the
gold location, usually the country, in the predicted location
string; every gold record has a location. Model classes map onto
the eight guide classes by a fixed table;
the table was written together with the scorer, after the benchmark
was annotated. The model returned 643 items. Thirty-three carry no numeric value
(vague quantities) and are not scored, and 6 numeric items could not
be located in the report text; these 6 are left out of the 604
scored predictions, and counting them as errors would lower value
precision from 0.942 to 0.933. The as-of date is scored
separately, on the 627 gold records with a day-precise date, and is
not part of any joint score. The effective date applies the
pipeline's document-date rule when a claim states no day of its own.
It is correct for 83.7\% of recovered records, almost entirely
through that rule; the days the model states itself match in 8.5\%.
The rule was revised on 3 December 2026, after a first comparison
with this benchmark, so the date figure is a development estimate;
the extraction prompt, schema, and model were last changed on 20
August 2026. Requiring the effective date together with value,
class, and unit, without the location, would give joint recall
0.476 over all 633 gold records; with the location as well, 0.333.

\paragraph{Statistics.} All intervals are percentile bootstraps.
Differences and intervals are computed from unrounded scores, so
displayed values may not add up exactly.
Full-corpus staircase: 1{,}000 excerpt resamples. Paired
configuration and model contrasts: 2{,}000 paired excerpt
resamples. External benchmark: 2{,}000 document resamples over the
15 reports. The resampling unit is always the excerpt on HumSet and
the report on the external benchmark.

\end{document}